# Finite-Bit Predictive Capacity for Sequential Models

Mustafa Ergen | Department of Electronics and Communication Engineering, Istanbul Technical University, Istanbul, Türkiye

## Abstract

*How many bits must a trained sequence model store to predict well? We define the finite-bit predictive capacity* $C_\varepsilon(n,k)$ *as the smallest number of stored bits* $W$ *for which the minimax excess log-loss rate of a predictor trained on* $n$ *tokens is at most* $\varepsilon$*, over stationary order-*$k$ *Markov sources on* $V$ *symbols whose transition probabilities are at least* $\eta$*. The family has dimension* $d = V^k(V-1)$*. We conjecture that the minimax excess rate is of order* $\min\{\log V, d/n + 2^{-2W/d}\}$*, which places the storage threshold at* $W \approx (d/2)\log_2(n/d)$ *bits: the Shannon form of* $d$ *dimensions at signal-to-noise ratio* $n/d$*. Numerical experiments support the conjecture. An explicit lattice scheme reproduces both terms and the threshold for* $d$ *from 1 to 48, and for binary independent sources an exact Bayes lower bound and a worst-case upper bound agree within a factor of 3.5. For transformers whose context window equals the source order, lower bounds for the core problem carry over unchanged, and a compiled construction is expected to match them within* $O(d)$ *bits. Trained, uniformly quantized transformers instead store 120 to 7,300 times more bits than the lattice scheme at equal risk, a factor that falls as the training set grows and is about 1.4 to 3.6 times their parameter count divided by* $d$*. The rate is stated as a conjecture with a proof outline. The results concern a declared source family and do not determine the entropy rate of natural language or the capacity of a deployed model.*

## 1. Introduction

Shannon’s capacity formula [1] ties the rate of a channel to two physical resources, bandwidth and signal-to-noise ratio. No comparable statement exists for language models, where “capacity” can mean the entropy of the source, the amount of training data a model memorizes, or its predictive performance under model and data constraints.

This paper asks a model-side question with an operational answer: how many bits must a trained predictor retain to achieve a chosen predictive accuracy on a specified source family? It does not seek one universal number for “LLM capacity.” Parameter count alone cannot answer the question because real-valued parameters have no finite storage cost until their precision or description length is specified.

The proposed object is a finite-bit predictive risk. A training rule sees a sample, stores a $W$-bit model state, and predicts new tokens. We compare its expected code length with the code length available to a predictor that knows the source distribution. This makes the loss an excess over the source-specific optimum, not an estimate of the source entropy itself.

The contributions are as follows. First, we define the finite-bit predictive capacity $C_\varepsilon(n,k)$, the minimum stored state that meets an excess-rate target $\varepsilon$ on order-$k$ Markov sources (Section 2). Second, we state the candidate rate and its storage threshold, interpret them as a Shannon-type formula in which the family dimension $d$ acts as bandwidth and $n/d$ as signal-to-noise ratio (Section 3), and outline the proofs for independent and Markov sources (Section 4). Third, we define the capacity of a quantized transformer family and describe how the bounds transfer when the context window equals the source order (Section 5). Fourth, we report numerical checks of every term of the rate, an exact two-sided bound for binary sources, and the storage overhead of trained transformers (Section 6).

The rate is stated as a conjecture: the numerical results support it, and complete achievability and converse proofs remain to be written. Section 7 relates the problem to universal coding, quantized estimation, and memorization results, Section 8 discusses what the result would and would not say about large language models, and Appendix A lists the pass criteria fixed before the numerical runs.

# 2. Problem formulation

## 2.1 Source class

Let $A$ be a finite alphabet with $|A| = V$. For fixed order $k$ and a constant $\eta$ satisfying $0 < \eta < 1/V$, let $\mathcal{P}(k,\eta)$ be the family of stationary order-$k$ Markov sources for which every next-symbol transition probability is at least $\eta$. This interior condition excludes zero-probability transitions and gives a regular finite-dimensional family. Its transition-table dimension is $d = V^k(V-1)$. For $k = 0$, the class reduces to multinomial independent-and-identically-distributed sources with $d = V - 1$.

The bounded-transition assumption is a mathematical starting point, not a claim that natural language is a finite-order Markov process. It gives a controlled setting in which a minimax theorem may be proved. Later work could replace it with context trees or another explicitly stated source class.

## 2.2 Training, model state, and evaluation

Draw a training sequence $X^n$ from $P \in \mathcal{P}(k,\eta)$. A training encoder maps $X^n$ to a model state $m$ of at most $W$ bits. A fixed decoder maps $m$ to a predictor in the same order-$k$ Markov family. For $k = 0$, each state specifies a single-symbol distribution $q_m$, and its prediction on a fresh $T$-symbol block is the product distribution $q_m^T$. For $k > 0$, each state specifies a transition table $q_m(\cdot \mid s)$, one distribution for each context $s \in A^k$. This restriction prevents the decoder from using $W$ bits to specify an arbitrary distribution over all $V^T$ blocks. The architecture and decoding rule are treated as shared protocol; $W$ counts model-specific stored state. If a transformer has $N$ stored parameters represented with $b$ bits each and no additional compression, this convention gives $W$ approximately $Nb$.

For a source $P$ and decoded transition table $Q$, define the excess predictive rate as the stationary-context average of the transition KL divergences. It is the relative-entropy rate between the source and predictor. In the IID case this is simply $D_{\mathrm{KL}}(p \| q_m)$; over a fresh $T$-symbol block the expected excess code length is exactly $T$ times this quantity.

Let $\pi_P(s)$ be the stationary probability of context $s$ and $P(\cdot \mid s)$ the source transition law. Define

$$L(P,Q) = \sum_{s \in A^k} \pi_P(s)\, D_{\mathrm{KL}}\big(P(\cdot \mid s) \,\|\, Q(\cdot \mid s)\big).$$

For $k = 0$ there is one empty context, so $L(P,Q) = D_{\mathrm{KL}}(p \| q)$.

$$R_{n,k}^{*}(W) = \inf_{\varphi,\{Q_m\}} \; \sup_{P \in \mathcal{P}(k,\eta)} \; \mathbb{E}_{X^n \sim P}\big[L\big(P, Q_{\varphi(X^n)}\big)\big].$$

$$\text{Codebook size } \leq 2^W; \quad \varphi(X^n) \text{ selects one predictor } Q_m.$$

The infimum ranges over all encoders and codebooks with at most $2^W$ predictors. The expectation is over the training sample. For a finite block, this rate corresponds to expected excess log-loss per token after the initial context is supplied; for Markov sources the initial context is supplied, so no start-up cost enters the rate. Section 5 restricts the codebook to the predictors that a declared transformer family can realize.

## 2.3 Operational capacity

For a target excess predictive rate $\varepsilon$, define the finite-bit predictive capacity as the minimum model-state budget that meets it:

$$C_{\varepsilon}(n,k) = \min\big\{W : R_{n,k}^{*}(W) \leq \varepsilon\big\}.$$

If $\varepsilon$ is below the source-family sampling floor at the given $n$, no finite $W$ can meet the target. This definition makes the resource explicit: capacity is a bit budget conditional on source class, training size, and loss tolerance. It is not the number of parameters by itself.

# 3. Main results

The working conjecture is that, for fixed $V$, $k$, and $\eta$, in a regular asymptotic regime with $n$ much larger than $d$, the minimax excess predictive rate obeys the following form, up to constants depending on the fixed source family:

$$R_{n,k}^{*}(W) \asymp \min\left\{\log V,\ \frac{d}{n} + 2^{-2W/d}\right\}.$$

This expression is a conjecture. It is not proved here, and its uniform validity over all $W$ and $n$ is open. Section 6 tests the storage exponent, the sampling floor, and the location of the crossover numerically.

The $d/n$ term is the familiar scale expected from estimating a regular $d$-dimensional source with $n$ observations. The proposed $2^{-2W/d}$ term reflects the distortion expected when a $d$-dimensional fitted parameter is represented using $W$ bits. Equating these terms suggests a candidate storage threshold:

$$W_{\text{threshold}} \approx \frac{d}{2}\log_2\frac{n}{d}, \quad \text{when } n \text{ is substantially larger than } d.$$

Below this threshold, finite storage may dominate predictive error. Above it, additional model-state bits may not improve the rate until more training data or a richer source or predictor class changes the statistical floor. This interpretation depends on proving the conjectured rate; it is not a conclusion about existing frontier models.

*Formal statements.* The rate below is a conjecture: Section 4 outlines its proof, and the numerical results of Section 6 support it. The two statements that follow are conditional on it.

*Conjecture 1 (rate).* Fix $V$, $k$, and $\eta$, and let $d = V^k(V-1)$. There are constants $0 < c_1 \le c_2$, depending only on $V$, $k$, and $\eta$, such that

$$c_1 \min\left\{\log V,\ \frac{d}{n} + 2^{-2W/d}\right\} \le R_{n,k}^{*}(W) \le c_2 \min\left\{\log V,\ \frac{d}{n} + 2^{-2W/d}\right\}$$

for every $W \ge 0$ and every sufficiently large $n$. The case $k = 0$ is the IID case of Section 4.1.

*Corollary (capacity and threshold).* Under Conjecture 1, for every $\varepsilon$ between a constant multiple of $d/n$ and a constant, $C_\varepsilon(n,k) = (d/2)\log_2(1/\varepsilon) + O(d)$ . In particular, storage error falls to the sampling floor at $W = (d/2)\log_2(n/d) + O(d)$ bits.

*Conjecture 2 (transformers).* Under Conjecture 1, for a quantized causal transformer family that contains the compiled transformer of Section 5 and whose context window equals $k$, $|C_\varepsilon^{\mathrm{TF}}(n,k) - C_\varepsilon(n,k)| = O(d)$ for the same range of $\varepsilon$. Section 5 sketches the argument: the converse transfers because such a transformer is a codebook of order-$k$ predictors, and achievability follows from a compiled construction.

*Analogy with Shannon capacity.* The candidate rate has the structure of the capacity formula $C = B\log_2(1 + \mathrm{SNR})$ [1]. The family dimension $d = V^k(V-1)$ plays the role of bandwidth: it counts the real parameters to be conveyed, as $2B$ counts real dimensions per second. The ratio $n/d$ plays the role of the signal-to-noise ratio: each transition probability is estimated from about $n/V^k$ observations of its context, so its relative sampling variance is of order $d/n$. The threshold $W_{\text{threshold}} \approx (d/2)\log_2(n/d)$ is then $d$ dimensions at half the logarithm of that ratio each, the analogue of $(1/2)\log_2(1 + \mathrm{SNR})$ per dimension. To first order it equals Rissanen’s parametric redundancy $(d/2)\log_2 n$ [2], which by the redundancy–capacity theorem is the capacity of the channel from the unknown source to its training sample. By data processing, a stored state carries no more information about the source than this, so bits stored beyond it describe sampling noise. The storage term $2^{-2W/d}$ is the Gaussian distortion–rate law: each additional bit per dimension divides the error by four until the sampling floor $d/n$ is reached. The bound $\eta$ plays the role of the power constraint, limiting the parameter region and entering the constants, and for transformers the context window $c$ adds a third resource (Section 5). The analogy is structural rather than formal: $C_\varepsilon$ is the smallest budget that meets a loss target, a rate–distortion quantity, not a maximum transmission rate.

# 4. Proof outline for IID and Markov sources

## 4.1 IID sources

The first case is $k = 0$, so the unknown source is a $V$-symbol distribution and $d = V - 1$. Each decoder state must specify one categorical predictor $q_m$, and the $T$-symbol predictor is $q_m^T$. Since $D_{\mathrm{KL}}(p^T \| q_m^T) = T\, D_{\mathrm{KL}}(p \| q_m)$, the per-token risk reduces exactly to expected categorical KL loss. This strips away context dependence while preserving the core tradeoff between sample size and model-state bits.

1. Upper bound: construct a smoothed empirical distribution with expected squared error $O(d/n)$. Build a $\delta$-net of the interior simplex with at most $2^W$ points, where $\delta$ is of order $2^{-W/d}$, and encode the nearest net point. On the interior simplex, KL divergence is bounded above by a constant times squared Euclidean distance. This gives risk $O(d/n + 2^{-2W/d})$, with constants depending on $V$ and $\eta$; use a fixed uniform predictor to obtain the $\log V$ cap.
2. Statistical lower bound: use a standard packing or Assouad argument on the interior simplex to show that even an unrestricted estimator has minimax KL risk at least $c\, d/n$.
3. Storage lower bound: any codebook of at most $2^W$ categorical predictors has worst-case KL covering radius at least $c\, 2^{-2W/d}$, by the metric-entropy lower bound for a $d$-dimensional simplex. The encoder can only select a codeword, so training data cannot beat this radius for every source. Combining the two lower bounds gives their maximum, which is within a factor of two of their sum. A complete proof also has to state the finite-sample ranges and all dependence on $V$ and $\eta$.

## 4.2 Fixed-order Markov sources

For $k$ greater than zero, the predictor is a transition table. The per-token risk is the stationary-context weighted sum of transition KL divergences. The lower bound packs the $V^k$ transition simplices; the upper bound estimates and quantizes each context distribution. Because every transition is at least $\eta$, each length-$k$ context has positive stationary probability, and the finite-state chain is uniformly mixing for fixed $V$, $k$, and $\eta$. A complete proof has to control the random context counts and show exactly how the constants depend on $\eta$ and $k$. Supplying the initial $k$-symbol context avoids mixing startup cost into the rate definition.

# 5. Transformer capacity

Given Conjecture 1, the link to transformers needs one definition and two bounds. Fix a causal transformer family $\mathcal{T}$ with context window $c \geq k$, fixed depth, width, and number of heads, and weights on a $b$-bit grid. Turner [3] gives a precise description of the block that such a family stacks: masked multi-head self-attention followed by a multilayer perceptron, each with a residual connection and layer normalization on its input. As in Section 2.2, the architecture and decoding rule are shared protocol and the model-specific state is the weight vector $\theta$, so $W = Nb$ for $N$ weights stored without further compression. Restricting the codebook in the definition of $R_{n,k}^*(W)$ to predictors $Q_\theta$ realizable by $\mathcal{T}$ defines the transformer risk $R_{n,k}^{\mathrm{TF}}(W)$ and the transformer capacity $C_\varepsilon^{\mathrm{TF}}(n, k) = \min\{W : R_{n,k}^{\mathrm{TF}}(W) \leq \varepsilon\}$. The encoder $\varphi$ may be any map from $X^n$ to weights, not only gradient training, so $C_\varepsilon^{\mathrm{TF}}$ measures what the architecture can store rather than what a training algorithm finds.

*Converse.* If the window equals the source order ($c = k$), each $Q_\theta$ depends only on the last $k$ tokens and is therefore an order-$k$ transition table. A $W$-bit transformer is then a codebook of at most $2^W$ order-$k$ predictors, with $\varphi$ as its encoder. The lower bounds planned in Sections 4.1 and 4.2 already hold for an unrestricted estimator and for any codebook of categorical predictors, because $D_{\mathrm{KL}}(p \| q) \geq ½ \| p - q \|_1^2$ by Pinsker’s inequality, so they apply to $R_{n,k}^{\mathrm{TF}}(W)$ unchanged.

*Achievability.* For any $c \geq k$, a compiled transformer reads only the last $k$ tokens: $k$ attention heads copy them into separate blocks of the residual stream, a ReLU layer with $V^k$ units detects the context $s$, a second ReLU stage removes softmax leakage, and the output layer stores a logit table $\theta(\cdot | s)$ with one logit per row fixed at zero. Only the $d = V^k(V - 1)$ free logits depend on the source. Every other weight is a constant fixed by $V$, $k$, and $c$ and, under the convention of Section 2.2, is shared protocol. The encoder is the Stage 3 scheme in logit space: form the Laplace estimate from $X^n$, take log-ratios, clip them to the range allowed by $\mathcal{P}(k, \eta)$, and round each to $b$ bits, so $W = db$. The KL divergence between two softmax outputs is a Bregman divergence of the log-partition function, whose Hessian is a covariance matrix, so logits that differ by at most $\Delta/2$ in every coordinate are at most $\Delta^2/8$ apart. With grid step $\Delta \approx 2 \log(1/\eta) \, 2^{-b}$, rounding costs $O(\log^2(1/\eta) \, 2^{-2W/d})$ nats per token. A cross term between estimation and rounding error is absorbed by Pinsker’s inequality at the cost of a factor of two, so $R_{n,k}^{\mathrm{TF}}(db) = O(d/n + \log^2(1/\eta) \, 2^{-2b})$, the conjectured rate.

Under Conjecture 1, the converse and this construction give $|C_{\varepsilon}^{\mathrm{TF}}(n, k) - C_{\varepsilon}(n, k)| = O(d)$ bits for every target $\varepsilon$ above a constant multiple of $d/n$, with constants that depend on $V$, $k$, and $\eta$ but not on $n$ or $\varepsilon$. The transformer storage threshold is therefore $(d/2) \log_2(n/d)$ to leading order. If every weight is instead counted at $b$ bits, as in Stage 4, the constant weights multiply $W$ by a factor that depends on $V$, $k$, and $c$ but not on $n$. On this reading, the overhead of $6.7 \times 10^2$ to $4.7 \times 10^3$ found in Section 6.6, which stays between 1.4 and 2.0 times $N/d$ in every setting of Table 2 and between 1.5 and 3.6 for the smaller networks of Table 4, is a cost of gradient training and uniform per-weight quantization rather than a limit of the architecture.

*Longer windows.* For $c > k$ the converse fails, because the network can estimate the source from its own context and hold that estimate in the key–value cache rather than in its weights. An in-context Laplace estimator reaches an excess rate of order $d/c$ once $c$ is much larger than $d$, with no source-specific weight bits. Edelman et al. [4] show that small transformers trained on random Markov chains learn statistical induction heads that compute such in-context estimates, and Rajaraman et al. [5] show that constant depth suffices to represent them for any fixed order. A rate for longer windows therefore has to add $c$ as a third resource and count the cache, whose size Serret [6] tabulates, as a second stored budget. That case is left open here. Stage 4 used $c = 32 < d = 48$, so in-context estimation could contribute little there.

*Numerical check (Stage 5).* This check has not been run. A direct test would build the compiled transformer for the Stage 4 source ($V = 4$, $k = 2$, $d = 48$) and confirm in FP32 that it reproduces the Laplace table up to floating-point error. It would then round only the logit table to $b \in \{2, \ldots, 12\}$ bits and plot the excess rate against $W = db$ next to the Stage 3 lattice curve and the Stage 4 networks. If the construction is right, the compiled curve runs parallel to the lattice curve, offset by $O(d)$ bits, and the trained networks lie a further factor of about $N/d$ to the right. Counting the constant weights at $b$ bits as well should shift the compiled curve by a fixed factor.

The argument of this section is a sketch, not a complete proof, so the conjectured rate applies to finite-bit sequential predictors generally and supports only conditional statements about language models.

## 6. Numerical results

This section reports a numerical check of the conjectured rate in Section 3, run on a single NVIDIA Jetson Orin Nano. Every stage uses sources simulated from $\mathcal{P}(k, \eta)$ with $\eta = 0.02$, so no corpus is needed. Simulation cannot prove the conjecture. It can expose a wrong exponent, threshold, or dimension count, and it calibrates the constants that a proof has to deliver. Stages 1–3 and the training-free checks of Section 6.7 run on the CPU with NumPy; Stage 4 trains small networks on the GPU, and the smaller networks of Section 6.7 train on the CPU. The scripts (fbpc_check.py for Stages 1–3, fbpc_stage4.py for Stage 4, and fbpc_corner.py and fbpc_stage4b.py for Section 6.7) and their result files are available at https://github.com/mustafaergen-art/finite-bit-predictive-capacity.

### 6.1 Stage 1: IID sources and an explicit $W$-bit scheme

Take $V \in \{2, 4, 8\}$, so $d = V - 1 \in \{1, 3, 7\}$, and $n \in \{10^2, 10^3, 10^4, 10^5, \infty\}$, where $n = \infty$ gives the encoder the source itself. In each of 20,000 trials, draw $p$ uniformly from the interior simplex, draw counts $N$ from $\mathrm{Multinomial}(n, p)$, and form the Laplace estimate $\hat{p} = (N + 1)/(n + V)$. The encoder rescales $(\hat{p} - \eta)_+$ to sum to one and rounds it to the nearest grid point $j/M$, where $j$ has nonnegative integer entries summing to $M$; the decoder returns $q = \eta + (1 - V\eta) \, j/M$, which lies in $\mathcal{P}(0, \eta)$. The grid has $\binom{M+V-1}{V-1}$ points, so $W = \log_2 \binom{M+V-1}{V-1}$. $M$ runs from 1 to 8192 in steps of a factor $\sqrt{2}$, with $W = 0$ (the uniform predictor) and $W = \infty$ (no rounding) as end points.

The recorded risk is $D_{\mathrm{KL}}(p\|q)$ in nats, averaged over trials. It is the average risk of one explicit scheme under a uniform prior, so it traces the shape of the achievability bound rather than the minimax risk itself.

## 6.2 Stage 2: two-sided check for $V = 2$

Stage 1 exercises only an upper construction. For $V = 2$ the converse side can be computed too. Given the training count, the expected KL loss depends on the predictor only through the posterior mean, so the Bayes-optimal $W$-bit encoder clusters posterior means under KL divergence; in one dimension those clusters are intervals of counts. Dynamic programming over count intervals therefore yields the exact Bayes risk of the best $W$-bit scheme under a Jeffreys prior on $[\eta, 1 - \eta]$, discretized to 2,001 points, and this risk lower-bounds $R^*_{n,0}(W)$. The upper curve is the worst-case risk, over 4,001 sources, of the Laplace estimate encoded into $2^W$ cells equally spaced in $\arcsin \sqrt{p}$. Run $n \in \{100, 300, 1000\}$ and $W = 0, 1, \ldots, 10$. If the conjecture holds for $d = 1$, the upper-to-lower ratio stays bounded over the whole grid and approaches one once $W$ passes the crossover; a ratio that keeps growing with $n$ would contradict the claimed rate.

## 6.3 Stage 3: order-$k$ Markov sources

Repeat Stage 1 for $(V, k) \in \{(2, 1), (2, 2), (4, 1), (4, 2)\}$, so $d = V^k(V - 1) \in \{2, 4, 12, 48\}$. In each of 500 trials, draw every transition row uniformly from the interior simplex, compute the stationary context law $\pi_P$, supply an initial context drawn from $\pi_P$, and simulate one chain whose transition counts are read at $n = 10^3$, $10^4$, and $10^5$; $n = \infty$ is included as in Stage 1. Each row is Laplace-estimated and rounded with the same $M$, so $W = V^k \log_2 \binom{M+V-1}{V-1}$. The risk is $L(P, Q)$ from Section 2.2, computed exactly from $\pi_P$. This stage checks that $V^k(V - 1)$ is the operative dimension and that random context counts add nothing beyond $d/n$, such as a $\log n$ factor.

## 6.4 Stage 4: quantized transformers

Stage 4 runs the bridge of Section 5 as a measurement rather than a theorem. Draw three order-2 sources with $V = 4$ ($d = 48$) and $\eta = 0.02$, as in Stage 3. For each source and $n \in \{10^4, 10^5, 10^6\}$, train a two-layer causal transformer with four heads, context length 32, learned positions, and no dropout on one fixed sample of $n$ tokens, holding out its last 10% for validation. Use width 64 (about $1.0 \times 10^5$ parameters) and width 32 (about $2.7 \times 10^4$) so that $N$ varies at a fixed source. Each network stacks two of the blocks described by Turner [3]: masked multi-head self-attention, then a multilayer perceptron with one hidden layer of $4D$ units, each on a residual path with layer normalization on its input, where $D$ is the width. Learned token and position embeddings feed the first block, and a final layer normalization and a linear output layer follow the last. A block has $12D^2 + 13D$ parameters and the other layers have $(2V + c + 2)D + V$, where $c = 32$ is the context length, so $N = 24D^2 + 68D + 4$: 102,660 parameters at $D = 64$ and 26,756 at $D = 32$. Each configuration is trained with three seeds for a fixed budget of 3,000, 8,000, and 20,000 steps at the three values of $n$, with warmup and cosine decay. The learning rates, $10^{-4}$ for width 64 and $5 \times 10^{-4}$ for width 32, come from a sweep on a fourth source held out at $n = 10^5$. Nine further models repeat width 64 at $n = 10^6$ with a learning rate of $2.5 \times 10^{-4}$ (Section 6.6). All results use the weights at the end of training, the final checkpoint; the validation split only monitors training. After FP32 training with AdamW, quantize every weight matrix and embedding to $b \in \{16, 12, 10, 8, 7, 6, 5, 4, 3, 2\}$ bits with symmetric per-row scales, keeping biases and normalization parameters at 16 bits. $W_{\mathrm{net}}$ counts every stored bit, including scales; the empirical entropy of the integer codes gives a compressed estimate. Evaluate $L(P, Q_{\mathrm{net}})$ on $2 \times 10^5$ fresh tokens by averaging $D_{\mathrm{KL}}(P(\cdot | s_t) \| Q_{\mathrm{net}}(\cdot | x_{<t}))$ over positions, where $s_t$ is the true order-2 context. Because the source is known, this estimates the excess rate itself rather than a corpus perplexity.

Report four quantities: the FP32 efficiency, which divides the network’s FP32 excess rate by $d/(2n)$; the knee $b^*$, the smallest $b$ at and above which the rate stays within 10% of FP32; the overhead $W_{\mathrm{net}}(b^*)/W_{\mathrm{lattice}}$, where $W_{\mathrm{lattice}}$ is the smallest budget at which the Stage 3 scheme reaches the same rate on the same source and $n$ (extend Stage 3 to $n = 10^6$ for this comparison); and how the knee in total bits shifts between the two widths. At $n = 10^5$ the Stage 3 scheme reaches twice its sampling floor with a few hundred bits, whereas a $10^5$-parameter network at 4 bits stores $4 \times 10^5$ bits, so overheads near three orders of magnitude are plausible. Their trend with $N$ and $n$ is the finding. Stage 4 does not test the conjecture; it measures how far the stored-precision count $Nb$ overstates the bits that a target rate requires.

## 6.5 Results: Stages 1–3

All six checks listed in Appendix A pass (Table 1 and Figs. 1–4). The storage slopes match $-2/d$ for all seven configurations, $d \in \{1, 2, 3, 4, 7, 12, 48\}$, which also confirms the Stage 3 dimension count. In Stage 2 the upper-to-lower ratio peaks at $W = 1$, grows only from 3.36 to 3.47 as $n$ rises from 100 to 1000, and falls to 1.03–1.05 at $W = 10$. For $d = 1$ the two curves therefore bracket $R^*_{n,0}(W)$ within a factor of 3.5 over the whole grid.

**Table 1.** Stage 1–3 checks from the Jetson Orin Nano run.

| Check | Criterion (Appendix A) | Jetson result |
| --- | --- | --- |
| Sampling floor | within 10% of $d/(2n)$ for $n/d \geq 100$ | 0.92–1.06 times $d/(2n)$ |
| Storage exponent | slope within 5% of $-2/d$ | 1.000–1.012 times $-2/d$ |
| Additivity | within 10% for $M \geq 4$ | largest deviation 6.9% |
| Threshold | $W_{\mathrm{x}}$ near $(d/2)\log_2(n/d)$ | within 7% for $n/d \geq 100$; +16% at $n/d < 25$ |
| Two-sided bound | upper-to-lower ratio bounded in $n$ | peaks 3.36, 3.44, 3.47 at $n = 100, 300, 1000$ |
| Dimension | scaling with $V^k(V-1)$ | floors and slopes hold for $d \in \{2, 4, 12, 48\}$ |

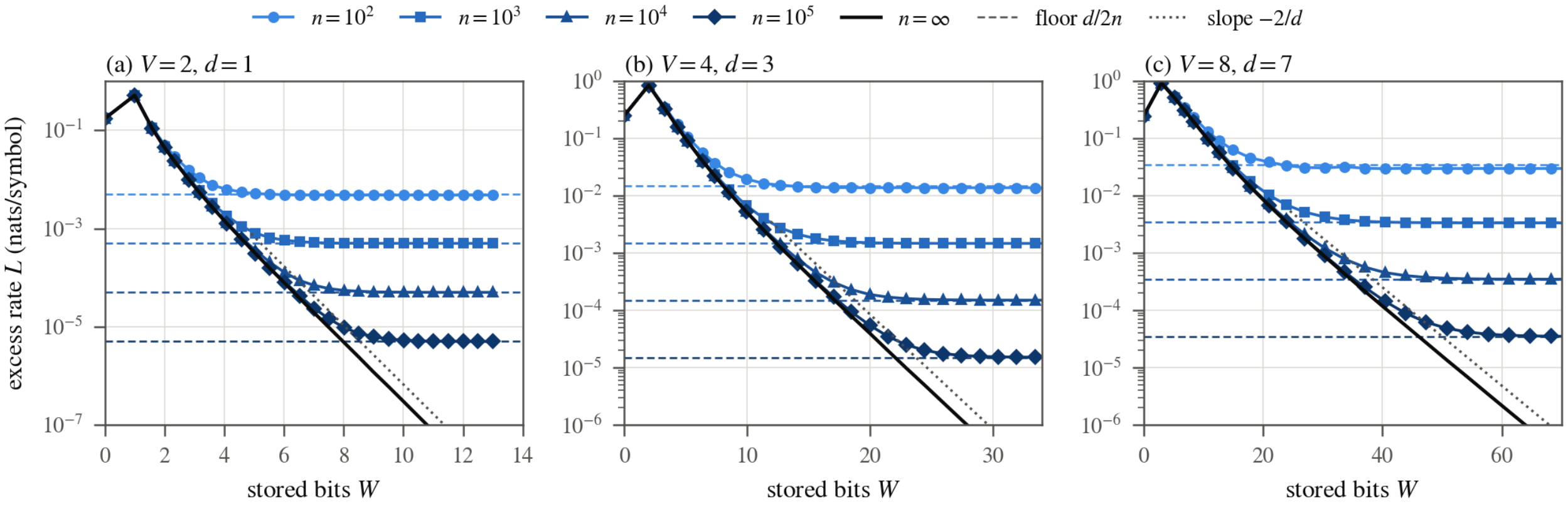

**Fig. 1.** Storage–sampling trade-off for IID sources on $V = 2, 4, 8$ symbols ($d = V - 1$). Each curve is the excess rate $L$ (nats/symbol) of the Laplace estimator quantized to the simplex grid $\{j/M\}$, using $W = \log_2\binom{M+V-1}{V-1}$ bits, averaged over $T = 20{,}000$ distributions drawn uniformly from $\mathcal{P}(0, \eta)$, $\eta = 0.02$. Colored curves: $n = 10^2, \ldots, 10^5$ samples (light to dark); black: $n = \infty$ (quantization error only). Dashed lines: sampling floor $d/(2n)$. Dotted line: reference slope $-2/d$ in $\log_2 L$ per bit. The fitted $n = \infty$ slopes are −2.018, −0.673, and −0.289, against −2, −2/3, and −2/7; the finite-$n$ curves agree with the sum of floor and quantization error to within 5.6%.

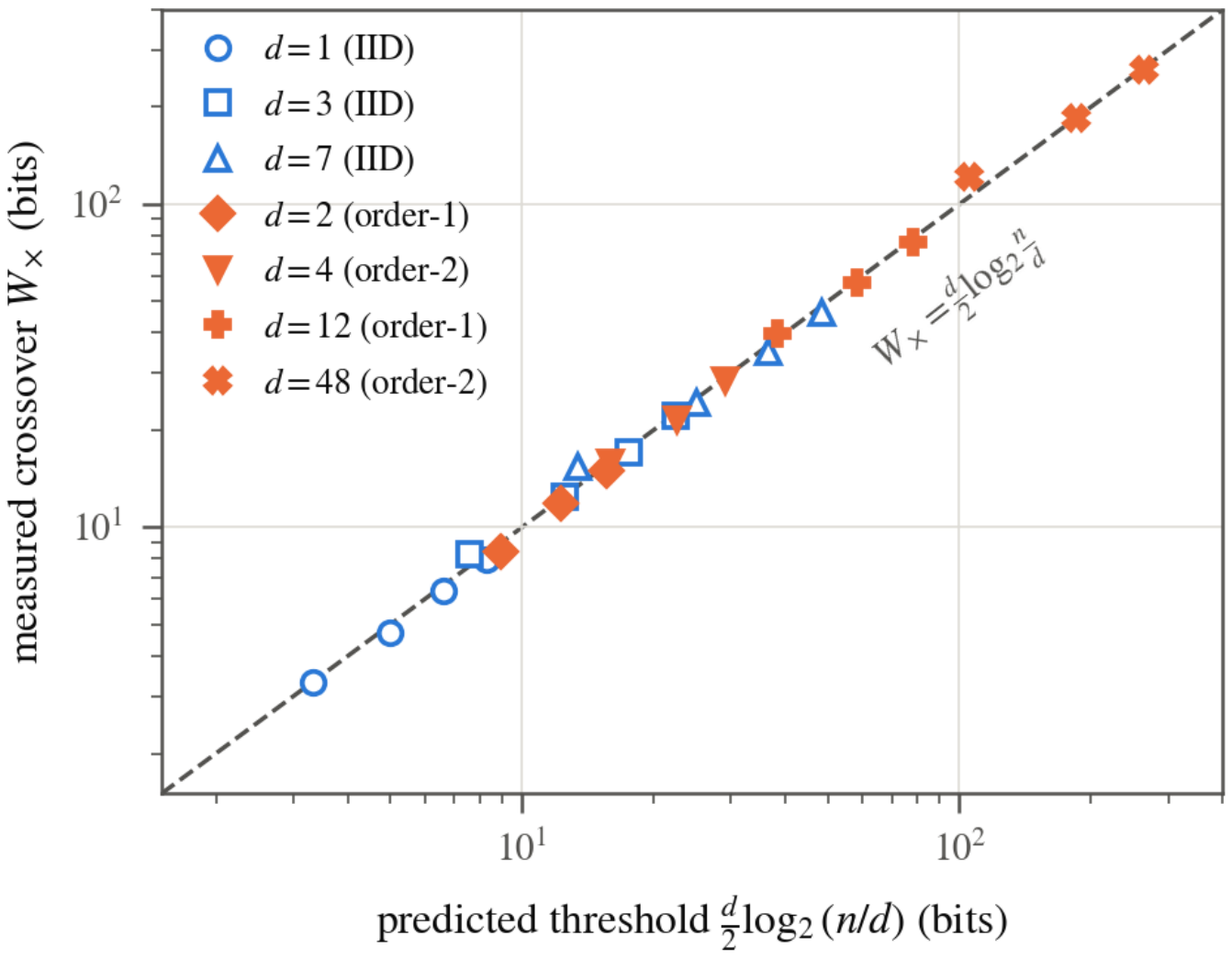

**Fig. 2.** Measured storage threshold against the conjectured value $(d/2)\log_2(n/d)$ for all 24 source and sample-size pairs: IID sources with $d = 1, 3, 7$ (open markers, $10^2 \leq n \leq 10^5$) and order-$k$ Markov sources with $(V, k) = (2, 1), (2, 2), (4, 1), (4, 2)$, that is, $d = 2, 4, 12, 48$ (filled markers, $10^3 \leq n \leq 10^5$). The crossover $W_\mathrm{x}$ is the smallest budget at which the best quantized risk falls to twice the sampling floor (log-interpolated between grid points). Dashed line: $W_\mathrm{x} = (d/2)\log_2(n/d)$. For $n/d \geq 100$ every point lies within 7% of the line; the largest deviations (+15% for $d = 7$, $n = 10^2$, and +16% for $d = 48$, $n = 10^3$) occur at $n/d < 25$, outside the asymptotic regime.

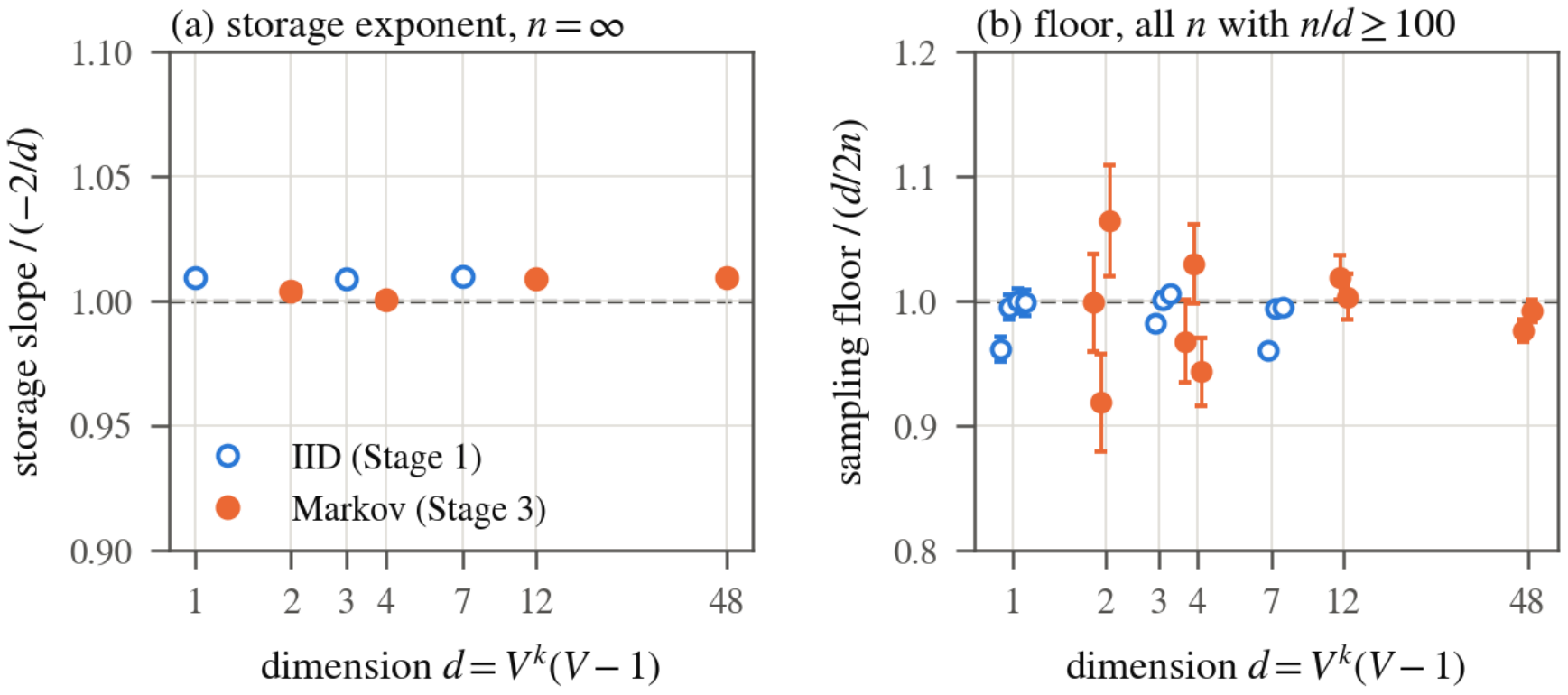

**Fig. 3.** Dimension dependence of both terms of the rate. (a) Fitted storage exponent at $n = \infty$ (slope of $\log_2 L$ against $W$ over the grids with $M \geq 8V$), normalized by the conjectured $-2/d$; all seven sources give 1.000–1.012, including $d = 48$ ($V = 4$, $k = 2$, fitted slope −0.042). (b) Sampling floor normalized by $d/(2n)$ for every sample size with $n/d \geq 100$ (points offset horizontally by $n$), with ±1 standard error; all lie in [0.92, 1.06]. Open markers: IID sources (Stage 1, $T = 20{,}000$ distributions); filled markers: Markov sources (Stage 3, $T = 500$ sources, risk weighted by the stationary context law).

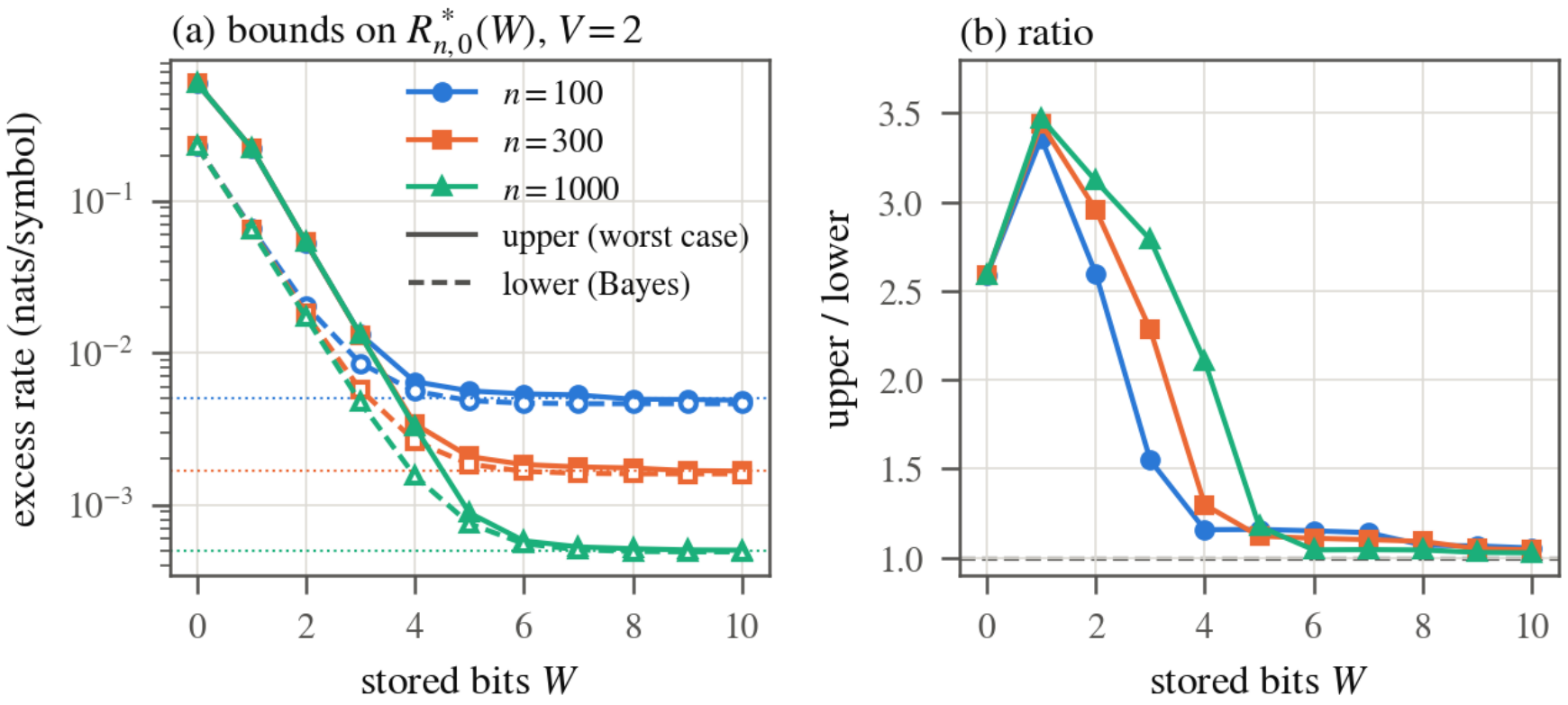

**Fig. 4.** Two-sided bounds on the $W$-bit minimax risk $R^*_{n,0}(W)$ for $V = 2$, $n = 100, 300, 1000$, and $\eta = 0.02$. (a) Lower bound (dashed, open markers): exact Bayes risk of the best $W$-bit scheme under a discretized Jeffreys prior on $[\eta, 1 - \eta]$, computed by dynamic programming over count intervals. Upper bound (solid): worst-case risk over $p \in [\eta, 1 - \eta]$ of a $2^W$-cell codebook uniform in $\arcsin \sqrt{p}$ applied to the add-one estimate. Dotted lines: $1/(2n)$. (b) Ratio of the bounds. It peaks at 3.36, 3.44, and 3.47 (at $W = 1$), falls below 1.2 once $W$ exceeds the threshold $(1/2) \log_2 n$ by about one bit, and is 1.03–1.05 at $W = 10$, so the bounds pin $R^*_{n,0}(W)$ to within a small constant factor at every $W$.

## 6.6 Results: Stage 4

All 54 Stage 4 models have been trained: three sources, three seeds, two widths, and three sample sizes (Table 2 and Figs. 5–7). No model is excluded: each has a knee at $b \leq 16$, and its rate at the knee lies above the lattice scheme’s floor. Efficiency divides a network’s FP32 excess rate by $d/(2n)$; on this scale the Laplace estimator itself scores 0.5–1.04.

**Table 2.** Stage 4 results at the final checkpoint over three sources and three seeds per setting: median, with minimum–maximum in parentheses. Efficiency is the FP32 excess rate divided by $d/(2n)$. † Rerun with learning rate $2.5 \times 10^{-4}$ instead of the $10^{-4}$ chosen by the sweep.

| $n$ | **Width ($N$)** | **Efficiency** | **Knee $b^*$ (bits)** | **Overhead** | **Overhead/($N/d$)** |
| --- | --- | --- | --- | --- | --- |
| $10^4$ | 32 (26,756) | 2.43 (1.69–4.39) | 6 (6–7) | 1,110× (1,008–1,231) | 1.99 (1.81–2.21) |
| $10^4$ | 64 (102,660) | 4.06 (2.95–7.27) | 5 (5–6) | 4,120× (3,737–4,686) | 1.93 (1.75–2.19) |
| $10^5$ | 32 (26,756) | 3.52 (2.80–5.36) | 7 (6–7) | 890× (795–974) | 1.60 (1.43–1.75) |
| $10^5$ | 64 (102,660) | 4.87 (3.51–5.72) | 7 (6–7) | 3,463× (2,888–3,613) | 1.62 (1.35–1.69) |
| $10^6$ | 32 (26,756) | 3.05 (2.84–4.28) | 8 (7–10) | 776× (670–921) | 1.39 (1.20–1.65) |
| $10^6$ | 64 (102,660) | 7.51 (5.25–8.82) | 8 (7–10) | 3,185× (2,872–3,880) | 1.49 (1.34–1.81) |
| $10^6$ | 64 (102,660) † | 4.03 (3.49–5.69) | 8 (7–8) | 2,902× (2,567–3,044) | 1.36 (1.20–1.42) |

The networks need $6.7 \times 10^2$ to $4.7 \times 10^3$ times more stored bits than the Stage 3 lattice scheme to reach the same excess rate, and the overhead falls only slowly as $n$ grows (Fig. 6). At every $n$ the width-64 overhead is about four times the width-32 overhead, close to the 3.8-fold ratio of their parameter counts, and the wider network’s FP32 excess rate is higher, so its extra parameters add stored bits without lowering the rate. Divided by $N/d$, the overhead is between 1.4 and 2.0 in every setting and falls as $n$ grows (Table 2). The precision knee rises with $n$, from 5–6 bits per weight at $n = 10^4$ to about 8 at $n = 10^6$ (Figs. 6 and 7). The rise is 1.2 bits per tenfold increase in $n$, pooled over both widths (1.1 with the rerun described below), against the 1.66 bits that $(1/2) \log_2(n/d)$ predicts. The grid of $b$ has no values 9 or 11, so knees above 8 bits are resolved only to within 2 bits. At full precision neither network reaches the sampling floor: the median efficiencies are 2.4–7.5, or 2.4–4.9 with the rerun. The rate still falls nearly as $1/n$, with log-log slopes between −0.86 and −1.01 on every source, so the networks stay a roughly constant factor above $d/(2n)$ and do not meet a floor. Entropy-coding the integer weight codes lowers the overhead by only 3–6%.

The width-64 row at $n = 10^6$ appears twice in Table 2. Its learning rate, $10^{-4}$, is the smallest value in the sweep and was tuned at $n = 10^5$, and these models are undertrained: a rerun of the nine models at $2.5 \times 10^{-4}$ (†) lowers the median efficiency from 7.51 to 4.03, with the same median knee and a 9% smaller overhead. The sweep used one run per learning rate, and its choice for width 64 rested on a 10% difference. Figs. 5–7 use the rerun for this setting; all other settings keep the sweep’s learning rates. The choice of checkpoint matters little for these networks: at every $n$ the best-validation and final FP32 rates differ by a median factor of at most 1.08, and no median efficiency in Table 2 moves by more than 15%. All results use the final checkpoint because it is reproducible: in a second training run of every model, final rates changed by at most 0.8%, whereas best-validation rates changed by up to 63% where the selected step moved.

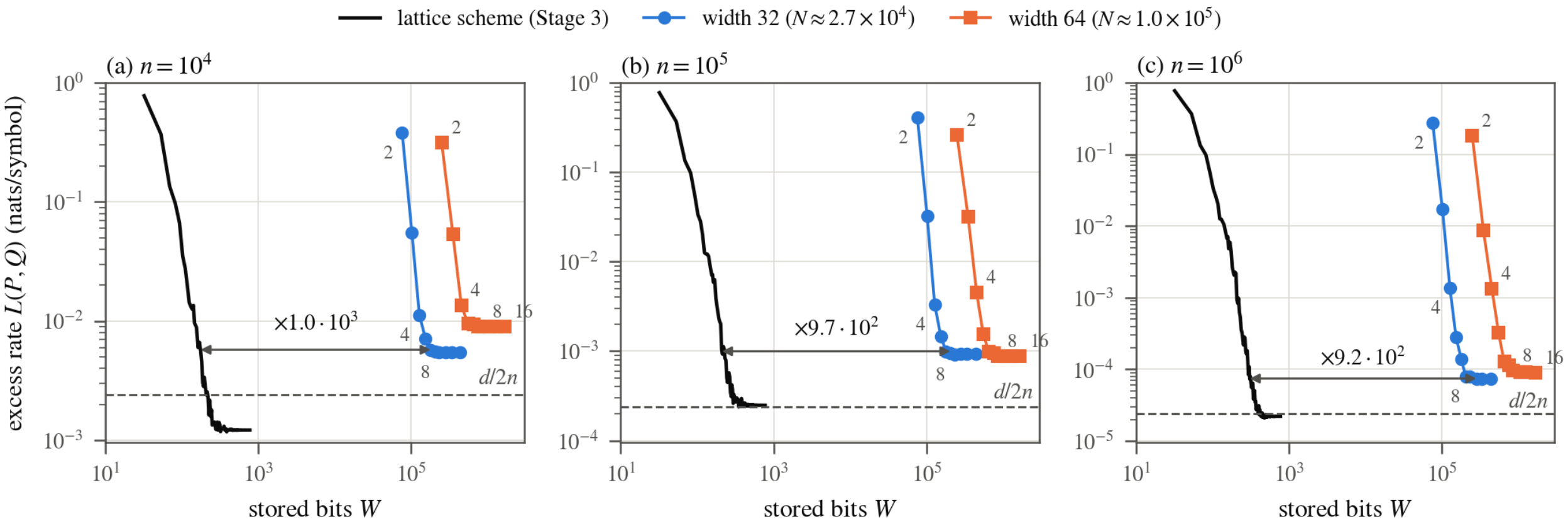

**Fig. 5.** Excess rate against stored bits for quantized transformers and the lattice scheme on an order-2 Markov source with $V = 4$ ($d = 48$, $\eta = 0.02$), for (a) $n = 10^4$, (b) $n = 10^5$, and (c) $n = 10^6$ training tokens. Black: Laplace estimator quantized to the simplex grid (Stage 3 scheme), fitted from the same sequence. Colored: two-layer causal transformers of width 32 ($N = 26{,}756$ parameters) and width 64 ($N = 102{,}660$), taken at the final checkpoint, with every weight matrix quantized to $b$ bits per weight (per-row symmetric codes, fp16 scales, biases, and normalization parameters). Each point is the median over three training seeds, and labels give $b$; $W$ counts all stored bits. In (c), width 64 uses the rerun with learning rate $2.5 \times 10^{-4}$. Dashed lines: $d/(2n)$. Arrows: the extra storage the width-32 network needs at its precision knee compared with the lattice scheme at the same excess rate ($1.0 \times 10^3$, $9.7 \times 10^2$, and $9.2 \times 10^2$).

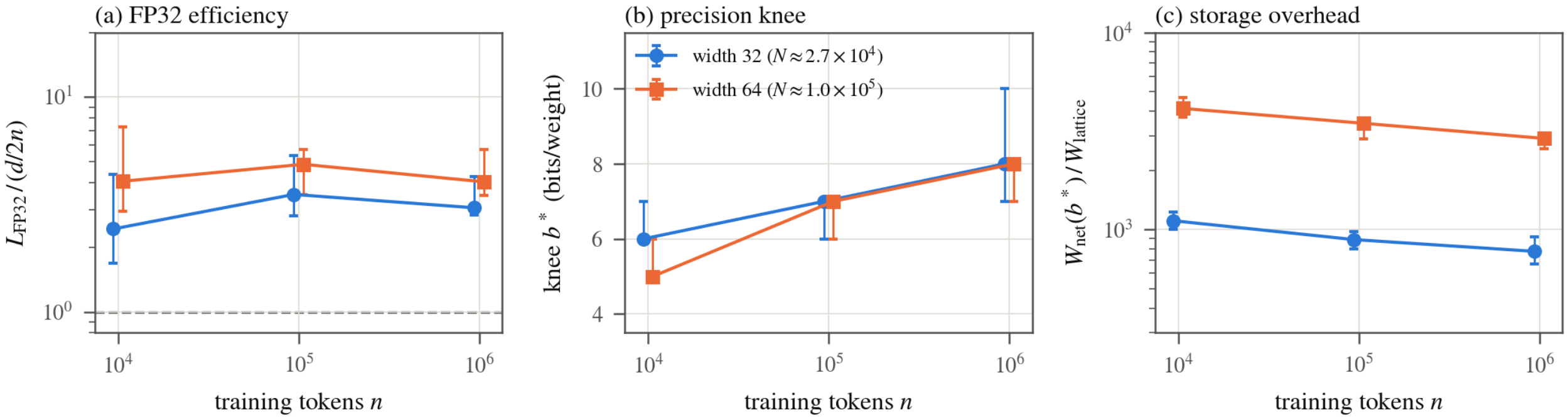

**Fig. 6.** Summary of Stage 4 at the final checkpoint over three sources and three seeds per setting (markers: median; bars: minimum to maximum over the nine models). (a) FP32 excess rate normalized by $d/(2n)$. Medians are 2.43, 3.52, and 3.05 (width 32) and 4.06, 4.87, and 4.03 (width 64) for $n = 10^4, 10^5, 10^6$, so neither network reaches the sampling floor. Width 64 at $n = 10^6$ uses the rerun with learning rate $2.5 \times 10^{-4}$; the sweep’s $10^{-4}$ gives a median of 7.51. (b) Precision knee $b^*$, the smallest $b$ for which every $b' \geq b$ keeps the rate within 10% of FP32. It rises from 5–6 bits at $n = 10^4$ to 8 bits at $n = 10^6$. (c) Storage overhead $W_{\mathrm{net}}(b^*)/W_{\mathrm{lattice}}$, where $W_{\mathrm{lattice}}$ is the budget at which the lattice scheme matches the network’s rate at $b^*$. It ranges from $6.7 \times 10^2$ to $4.7 \times 10^3$ and decreases slowly with $n$. Entropy-coding the integer weight codes lowers it by only 3–6%.

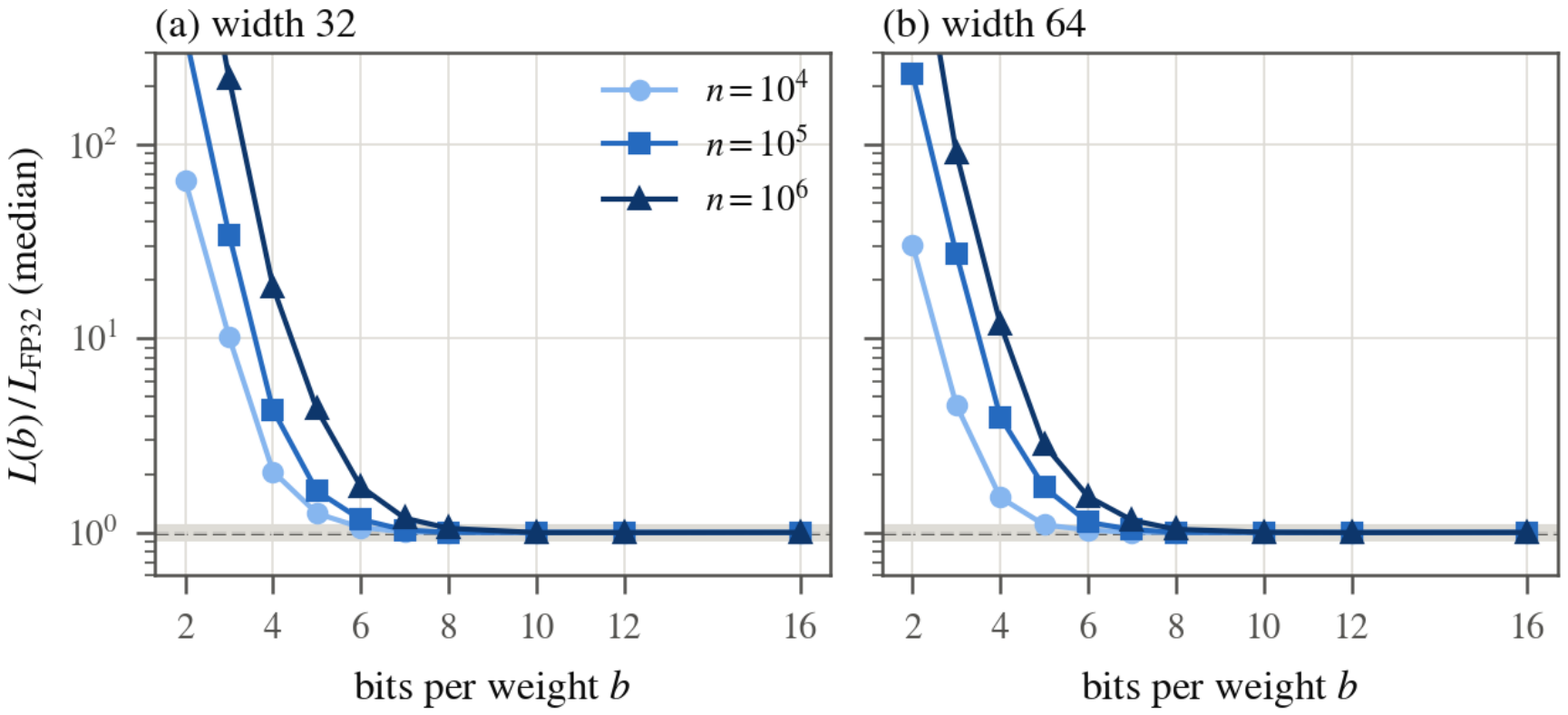

**Fig. 7.** Rate inflation $L(b)/L_{\mathrm{FP32}}$ against bits per weight for (a) width 32 and (b) width 64; median over three sources and three seeds at the final checkpoint. Width 64 at $n = 10^6$ uses the rerun with learning rate $2.5 \times 10^{-4}$. The shaded band marks ±10%. Below the knee the inflation grows by roughly an order of magnitude per bit removed. The knee moves to higher precision as $n$ increases, because the smaller FP32 rate at larger $n$ leaves less room for quantization error.

## 6.7 Corner cases: binary alphabet and few parameters

Four further checks probe the smallest cases: a binary alphabet ($V = 2$), sources with $d = 1$, 2, and 4, models with as many stored parameters as the source has free parameters or fewer, and very small $n$. They reuse the Stage 2 and Stage 3 computations and need no training. The Markov cases average over 500 random sources, and the misspecification floors over 4,000. Table 3 summarizes them.

*Smallest dimension.* For $d = 1$ the two-sided bounds of Stage 2 extend down to $n = 10$. For every $n$ from 10 to 1000 and every $W$ from 0 to 10, the worst-case risk of the Stage 2 codebook stays within a factor 3.5 of the exact lower bound. A single stored logit, the smallest instance of the compiled transformer of Section 5, stays within a factor 6.7 and reaches the sampling floor about one bit later. At $n = 10$ and $n = 30$ the lower-bound floor is 0.74 and 0.86 times $1/(2n)$, so the leading-order floor overstates the risk for very small $n$.

*As many parameters as the source.* With one stored parameter per context ($N = d$) and $k = 1$ or 2 ($d = 2$ or 4), the unquantized risk is 0.91 to 1.03 times $d/(2n)$ for $n$ from $10^3$ to $10^5$. The smallest precision at which the risk falls to twice that floor is within one bit per parameter of $(1/2)\log_2(n/d)$, whether the grid is uniform in $\arcsin\sqrt{p}$, in the logit, or in $p$, and each further bit divides the storage error by about four.

*Fewer parameters than the source.* A model with fewer parameters than the source cannot reach the floor at any precision. For order-2 binary sources, the best order-0 model (one parameter) has a median excess rate of 0.108 nats per token and the best order-1 model (two parameters) 0.054, even with unlimited data and precision. At $n = 10^3$ these are 54 and 27 times $d/(2n)$. This misspecification floor is a third term, absent from Conjecture 1 because the decoder of Section 2.2 can realize every transition table; the transformer statement of Section 3 needs the transformer family to do the same.

*Below one bit per parameter.* Budgets below one bit per parameter give no useful operating point. For $d = 4$ and $n = 10^4$, fewer than four bits in total leave the risk between 0.13 and 0.20 nats, against 0.20 at zero bits. One bit per parameter gives 0.063, and each further bit per parameter divides the risk by about 3.7.

**Table 3.** Corner cases with a binary alphabet ($V = 2$).

| Case | Setting | Result |
| --- | --- | --- |
| Smallest dimension | $d = 1$; $n = 10$ to 1000; $W = 0$ to 10 | Upper-to-lower ratio at most 3.5 (Stage 2 codebook) and 6.7 (one stored logit) |
| Very small $n$ | $d = 1$; $n = 10$ and 30 | Lower-bound floor 0.74 and 0.86 times $1/(2n)$ |
| $N = d$ | $d = 2$ and 4; $n = 10^3$ to $10^5$ | Floor 0.91 to 1.03 times $d/(2n)$; threshold within one bit per parameter of $(1/2)\log_2(n/d)$ |
| $N < d$ | Order-2 source ($d = 4$); $N = 1$ and 2 | Floor 0.108 and 0.054 nats per token (median) at any $n$ and $W$ |
| Below one bit per parameter | $d = 4$; $n = 10^4$; $W < 4$ | Risk 0.13 to 0.20 nats (0.20 at $W = 0$); 0.063 at $W = 4$ |

*Small trained networks.* A fifth check repeats Stage 4 with the smallest networks (Stage 4b). The sources are binary with $k = 1$ and 2 ($d = 2$ and 4): three test sources per order, and a fourth for the learning-rate sweep. The network is the Stage 4 block with one layer, one head, a context window of $k$ tokens, and width 1, 2, 4, 8, or 16, so $N$ runs from 34 to 3,410 and $N/d$ from 9 to 1,700. Each configuration is trained with three seeds at $n = 10^3$, $10^4$, and $10^5$ (270 models), with AdamW, warmup, and cosine decay for 3,000 steps (8,000 at $n = 10^5$), and is then quantized and scored as in Stage 4. Because the window equals the source order, the excess rate is computed exactly over the $2^k$ contexts. These networks train on the CPU, and the final checkpoint is quantized, as in Stage 4. The choice matters more here than it does there. The validation split holds only $0.1n$ tokens, and selecting on it partly fits its noise: at $n \geq 10^4$ and widths 4 to 16, the best-validation checkpoint has a median efficiency of 0.9 to 8.3, against 0.5 to 2.6 for the final checkpoint.

*Widths 1 and 2.* These networks do not learn the source. Their excess rate does not fall with $n$: for $k = 2$ the median stays near 0.021 nats per token at both widths, so the efficiency grows from 11 to 1,040 between $n = 10^3$ and $10^5$. For $k = 1$ the floor appears on the one test source whose two rows differ markedly (0.042 nats) and, at width 2, depends on the seed. These networks hold 9 to 45 times as many parameters as the source has free parameters, so a parameter count above $d$ does not by itself prevent a misspecification floor; the family must also be able to realize every transition table. The cause is the layer normalization before the output layer. It subtracts the mean of the $D$ components of a token representation and divides by their standard deviation, before a learned scale and shift [3]. With one unit the standardized value is zero, so the network returns the same prediction in every context and is an order-0 model whatever its other weights. With two units the standardized vector is $(1, -1)$ or $(-1, 1)$, apart from a narrow transition region created by the small constant that is added to the variance, so the network in effect switches between two predictive distributions. Two are enough for an order-1 source only when its two contexts fall on opposite signs, which is consistent with the dependence on the seed, and they cannot fit the four contexts of a general order-2 source. From three units on the standardized vector varies continuously.

*Widths 4 to 16.* These networks learn the source. Their excess rate falls with $n$ at log-log slopes of −0.9 to −1.3 for $k = 2$ and −0.4 to −1.2 for $k = 1$, and their median efficiency is 0.5 to 1.7 in 17 of the 18 settings of Table 4 and 2.6 in the other. The Laplace estimator scores 0.16 to 0.34 ($k = 1$) and 0.48 to 1.17 ($k = 2$) on the same samples, so with $d$ this small and three sources per order, values below one reflect the scatter of a few samples. The overhead $W_{\mathrm{net}}(b^*)/W_{\mathrm{lattice}}$ has medians from 136 to 5,180. Divided by $N/d$, it is 2.3 to 3.6 at $n = 10^3$, 1.7 to 2.5 at $n = 10^4$, and 1.5 to 2.3 at $n = 10^5$, where five of the six settings fall inside the band of 1.4 to 2.0 found in Table 2. This ratio compares the stored bits per weight at the knee with the bits per free parameter that the lattice scheme needs for the same rate. It falls with $n$, as in Stage 4, and more weakly with $N/d$. The smallest $N/d$ among the networks that learn is 70, so the regime in which $N$ is only a few times $d$ remains untested.

*Precision knee.* At widths 4 to 16 the knee rises with $n$. Its mean grows by 1.5 bits per decade of $n$ for $k = 2$ and by 1.3 for $k = 1$, pooled over widths, against the 1.66 bits per decade that $(1/2)\log_2(n/d)$ predicts. Eleven models have no knee at $b \leq 16$, because biases and normalization parameters stay at 16 bits, and seven reach a rate at the knee below the lattice scheme’s floor. Both groups are left out of the medians and fits. They are concentrated at large $n$ and width, which plausibly biases the measured slopes downward, and individual knees scatter by two to three bits within a setting. With best-validation checkpoints the pooled slopes are 1.0 and 0.1, so for these small networks the choice of checkpoint affects the knee as well as the efficiency. For the larger networks of Section 6.6 it does not: there the pooled slope is 1.2 bits per decade at either checkpoint.

**Table 4.** One-layer transformers trained on binary Markov sources (Stage 4b, final checkpoint). Entries are medians over three sources and three seeds for widths 4 / 8 / 16, with $N/d$ = 137 / 465 / 1,697 for $k = 1$ and 69.5 / 234.5 / 852.5 for $k = 2$. Models for which the knee or the lattice budget is undefined are excluded.

| **Order** | $n$ | **Efficiency** | **Knee $b^*$ (bits)** | **Overhead/($N/d$)** |
| --- | --- | --- | --- | --- |
| $k = 1$ ($d = 2$) | $10^3$ | 0.53 / 0.64 / 0.52 | 4 / 7 / 8 | 3.57 / 3.41 / 3.05 |
| $k = 1$ ($d = 2$) | $10^4$ | 0.52 / 0.53 / 0.53 | 7 / 10 / 8 | 2.33 / 2.39 / 1.98 |
| $k = 1$ ($d = 2$) | $10^5$ | 2.60 / 0.75 / 0.67 | 7.5 / 10 / 8.5 | 2.33 / 1.91 / 1.46 |
| $k = 2$ ($d = 4$) | $10^3$ | 1.64 / 1.73 / 1.54 | 5 / 3 / 5 | 3.50 / 2.32 / 2.56 |
| $k = 2$ ($d = 4$) | $10^4$ | 0.64 / 0.93 / 0.56 | 7 / 6 / 7.5 | 2.46 / 1.72 / 2.26 |
| $k = 2$ ($d = 4$) | $10^5$ | 1.42 / 0.68 / 1.29 | 7 / 7 / 10 | 1.96 / 1.59 / 1.68 |

## 7. Related work

The proposed problem sits at the intersection of universal prediction [7], quantized estimation, and transformer memorization. These literatures make a novelty check essential.

- Rissanen’s parametric redundancy [2] gives the unrestricted-representation benchmark. This paper asks how finite stored state changes predictive risk. Two-part minimum-description-length codes [2], [8] already describe the parameters to a precision of order $n^{-1/2}$, at a cost of about $(d/2) \log_2 n$ bits, so the conjectured threshold is not new in itself; the open question is the full risk–storage curve with a matching converse.
- Zhu and Lafferty [9] derived quantization-dependent minimax bounds for storage-constrained nonparametric regression, and for the Gaussian sequence model in a Euclidean ball [10] they found the exact risk–storage curve: the unquantized minimax risk plus an excess that decays as $2^{-2B}$ with $B$ bits per coordinate. The IID conjecture is the analogue of that curve for KL loss on the simplex, and because KL divergence and squared distance are equivalent on the $\eta$-interior, it should follow from their argument up to constants. Finite-bit estimation alone is therefore not new. What is specific to this paper is the sequential log-loss setting, the crossover between training size and storage, and the transformer question.
- Remote source coding [11], [12] shows that estimating the source and then compressing the estimate is optimal under squared error. The additive form $d/n + 2^{-2W/d}$ is the minimax counterpart of that separation.
- Jeon and Van Roy [13] use rate–distortion theory to derive scaling laws for error as a function of model and dataset size. Their analysis is Bayesian and counts parameters rather than stored bits, and it gives no minimax or architecture-specific bound.
- Kumar et al. [14] find empirically that the loss added by post-training quantization grows with the amount of training data, and Ouyang et al. [15] report a similar dependence. The threshold predicts this trend, since the bits needed per parameter grow as $(1/2) \log_2(n/d)$; Stage 4 shows the same trend at small scale, though more weakly than predicted: the knee rises by 1.2 bits per tenfold increase in training data (Section 6.6) and by 1.3 to 1.5 bits for binary sources (Section 6.7), against a predicted 1.66.
- Madden, Fox, and Thrampoulidis [16] bounded exact next-token interpolation capacity in decoder-only transformers. Their measure counts interpolated contexts; the proposed measure concerns fresh-sample prediction with a finite-bit state.
- Memorization estimates of about 2 bits per parameter [17] and 3.6 bits per parameter [18] motivate measuring stored bits, but they measure storage of arbitrary data, not minimax prediction on a source family, and do not give the proposed bound.
- For unrestricted $k$-state Markov chains, the minimax KL prediction risk carries an extra $\log \log n$ factor [19]. Requiring every transition to be at least $\eta$ should remove it, since every context is then visited about $n\pi_P(s)$ times; the Stage 3 floors of $d/(2n)$ are consistent with this.

This section is not a full review of constrained estimation, finite-precision learning, universal coding, quantized distribution estimation, and transformer capacity. Given the results above, the IID rate is best read as a lemma that follows from known arguments. What this paper adds is the operational definition of $C_\varepsilon$, a conjectured rate and threshold for order-$k$ Markov sources with numerical support, the transformer argument of Section 5, and the measured storage overhead of trained networks. Matching bounds and sharp constants for KL loss on the simplex remain open.

## 8. Discussion and limitations

Matching bounds would say how many model-state bits are sufficient or necessary for a target excess predictive rate on the declared source class after $n$ training tokens. With $N$ parameters stored at $b$ bits each, $W$ is approximately $Nb$ before compression, yielding a conditional storage-precision tradeoff.

It would not estimate English entropy, establish a universal memorization constant, or predict a frontier model without a justified architecture-to-theory mapping. Source entropy $H(P)$, data-specific memorization, and finite-bit predictive capacity remain distinct.

Within these limits, the setting separates three reasons why a trained model can miss a target rate $\varepsilon$. The first is storage: with a budget $W$ below $C_\varepsilon(n, k)$, no training rule attains $\varepsilon$ on every source of the family, because the infimum in $R_{n,k}^*(W)$ ranges over all maps from the training sample to a $W$-bit state. The second is expressiveness: if the family cannot realize every transition table, the excess rate has a floor that neither more data nor more bits remove (Section 6.7). The third is the efficiency of training: the networks of Sections 6.6 and 6.7 store about 1.4 to 3.6 times $N/d$ as many bits as the lattice scheme at equal risk. Only the third can be reduced by a better training method. A ceiling that persists across several training methods is therefore not by itself evidence of an architectural limit, since the methods may share the same inefficiency. Telling the second cause from the third takes a construction that shows what the family can realize without training, which is the role of the compiled transformer in Section 5.

Fig. 8 draws the conjecture as a map, with its constants set as the measurements suggest. The bits needed grow in proportion to the source dimension $d$, which grows with the alphabet size roughly as $V^{k+1}$, until the sampling floor reaches the target; beyond that point no number of bits is enough (panels a and b). Read the other way, the largest source that a $W$-bit model can learn grows in proportion to $W$ and then levels off at a ceiling set by the training size $n$ (panel c). The trained networks of Section 6.6 learn a source with $d = 48$ and store more than a thousand times the bits that the curve requires for it. At their budgets the curves are flat, which matches what Section 6.6 reports: more data lowered the risk and more parameters did not.

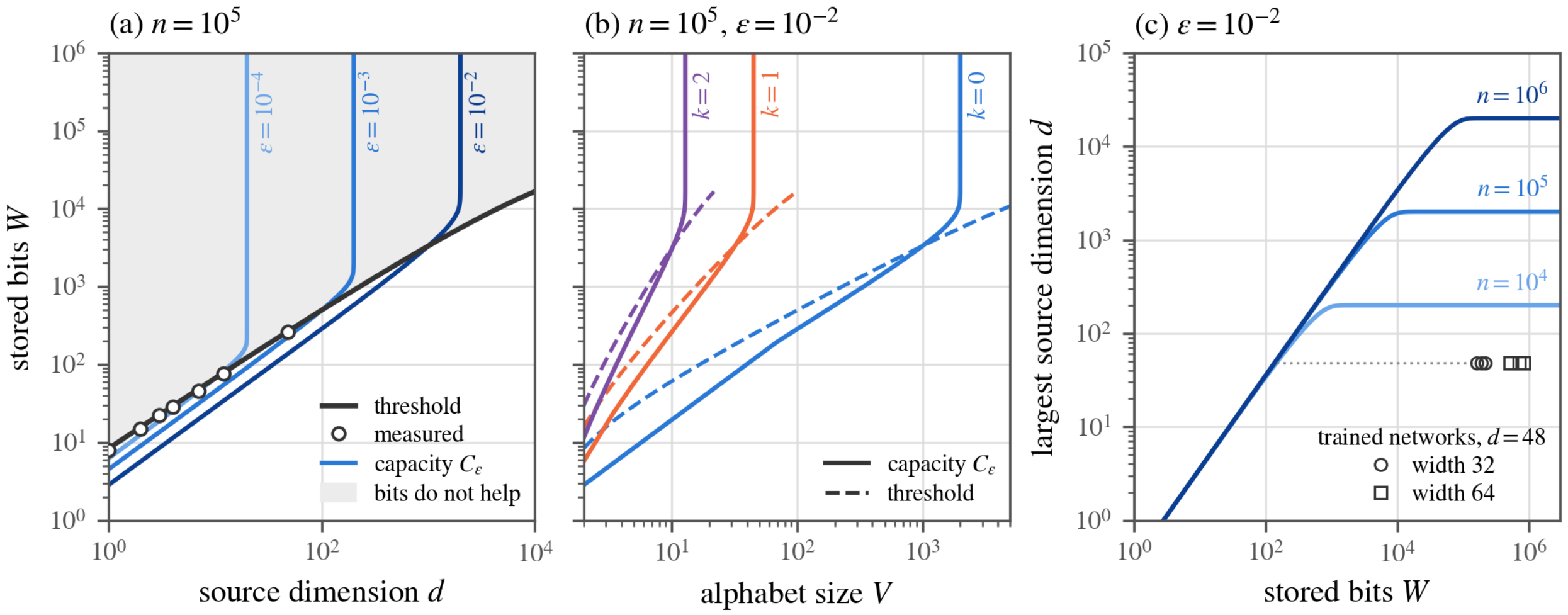

**Fig. 8.** The conjectured capacity drawn as a map. The figure involves no new experiment: the curves follow from the conjectured rate with its constants set as the measurements of Section 6.5 suggest, namely a sampling floor of $d/(2n)$ and a risk of twice the floor at the threshold $(d/2)\log_2(n/d)$. (a) Stored bits $W$ against the source dimension $d$ for $n = 10^5$. Blue curves: capacity $C_\varepsilon$ for $\varepsilon = 10^{-2}$, $10^{-3}$, and $10^{-4}$ nats per token; each turns vertical at $d = 2\varepsilon n$, where the floor reaches $\varepsilon$ and no $W$ suffices. Dark curve: the threshold; in the gray region above it, more bits do not lower the risk. Circles: measured crossovers of the lattice scheme at $n = 10^5$ (Fig. 2). The map stops at $d = n/10$, because the conjecture is stated for $n$ much larger than $d$. (b) The same curves against the alphabet size $V$ for orders $k = 0$, 1, and 2 at $\varepsilon = 10^{-2}$ (solid: capacity; dashed: threshold). (c) The largest source dimension that a $W$-bit model can learn to $\varepsilon = 10^{-2}$, for $n = 10^4$, $10^5$, and $10^6$ (light to dark). It grows in proportion to $W$ and levels off at $2\varepsilon n$. Markers: the trained networks of Table 2 ($d = 48$), placed at $N$ times their median knee $b^*$; the dotted line runs back to the roughly 140 bits at which the curves reach $d = 48$.

# Appendix A. Pass criteria for the numerical checks

The Stage 1–3 script prints six checks. If the conjecture holds, they should come out as follows.

- Harness: once $n/d$ is at least 100, the risk at $W = \infty$ is within 10% of $d/(2n)$, the leading-order KL risk of the Laplace estimator. A larger gap points to a bug, not a finding.
- Storage exponent: on the $n = \infty$ curves, the slope of $\log_2 L$ against $W$ over the fine-grid tail ($M$ at least $8V$) is within 5% of $-2/d$.
- Additivity: for $M$ at least 4, $L(n, W)$ is within 10% of $L(n, \infty) + L(\infty, W)$. A systematic excess would mean that the sampling and storage terms interact and that the sum in Section 3 needs revision.
- Threshold: let $W_{\mathrm{x}}$ be the smallest $W$ at which $L$ falls to twice its $W = \infty$ value. Between the two largest $n$, $W_{\mathrm{x}}$ should rise by $(d/2)\log_2 10$, about $1.66d$ bits per decade, within 10%, and sit near $(d/2)\log_2(n/d)$; the remaining offset calibrates the constant in the threshold.
- Two-sided bound: in Stage 2, the upper-to-lower ratio stays bounded as $n$ grows.
- Dimension: in Stage 3, floors scale as $V^k(V - 1)/(2n)$ and slopes as $-2/(V^k(V - 1))$. Scaling with $V - 1$ or $V^k$ alone would mean that the dimension count in Section 3 is wrong.